# Detector-Aware Surrogate-Symbol Phase Selection: Effective-Gain Alignment, Spectral Initialization, and Error-Probability Refinement

Zekeriya Uykan, *Senior Member, IEEE*

***Abstract*—Surrogate-symbol transmission turns co-channel interference between single-antenna transmitter–receiver pairs into useful signal by choosing discrete transmit phases from the channel matrix. We show by exhaustive search that the objective of its MaPRIS algorithm, not its search, limits the error rate: its global optimum leaves receivers in error even without noise. Yet error-free configurations exist in every tested channel. We develop a detector-aware chain of three components. Effective-gain-aligned MaPRIS (EG-MaPRIS) aligns the complete detector gain with the per-sweep complexity of MaPRIS. A training-free spectral reference provides the start: a rounded eigenvector of a gain-normalized channel matrix, with the best common rotation provably among $N$ candidates. A final sweep on the exact conditional error probability (BER-MaPRIS) enlarges the remaining margins. For eight pairs and eight phases, EG-MaPRIS lowers the symbol error rate of MaPRIS from $2.2 \times 10^{-2}$ to $3.6 \times 10^{-4}$; one sweep from the spectral reference reaches $2.5 \times 10^{-5}$. The final BER-MaPRIS sweep yields zero observed symbol errors over 1.36 million symbol decisions at medium interference, although the phase selection never sees the data. With ideal receiver-phase signaling at 38.5 dB SNR, this matches the exact error probability (0.018 expected bit errors) but is no universal zero-error guarantee. The gains persist from 4 to 16 pairs and degrade gracefully with channel-estimation errors; under fast fading, decision time decides the best pipeline.**

## I. INTRODUCTION

Co-channel interference (CCI) is usually suppressed or cancelled. Interference exploitation instead turns it towards the desired symbol, where it adds energy. Symbol-level constructive-interference precoding [1]–[3] does this at a multi-antenna transmitter that knows all data symbols. Surrogate-symbol transmission [4] does it for $N$ single-antenna transmitter–receiver pairs that share no data. Each transmitter sends a unit-magnitude surrogate symbol whose phase is chosen from a $K$-ary set using the channel matrix only. Each receiver applies a receiver phase, delivered over a separate control channel, before detection. The maximum phased-and-rotated interference support (MaPRIS) algorithm [4] selects the phases by coordinate ascent on the sum of the cosines of the effective angles. It descends from the shadow-cut formulation and complex-valued Hopfield networks of [5].

Two questions determine how well, and how fast, the phases can be chosen. Does the sum of cosines measure what the detector needs? And how should the search start, given that its local optimum depends on the initial phases? Learning to optimize [6]–[9] moves such searches offline, as in the companion work [10]. Phase-only quadratic problems also have well-understood spectral and semidefinite relaxations [11]–[14].

This paper finds that the objective matters most. It develops a *detector-aware* chain of three components (Fig. 1). EG-MaPRIS aligns what the detector actually sees. A weighted spectral initialization provides a strong start without training. BER-MaPRIS refines the phases on the exact error probability of the detector. The final sweep yields zero observed symbol errors over 1.36 million symbol decisions at medium interference, without supplying the data symbols to the phase-selection algorithms. Section VIII-A explains why this outcome is consistent with the exact error-probability model. The contributions are as follows.

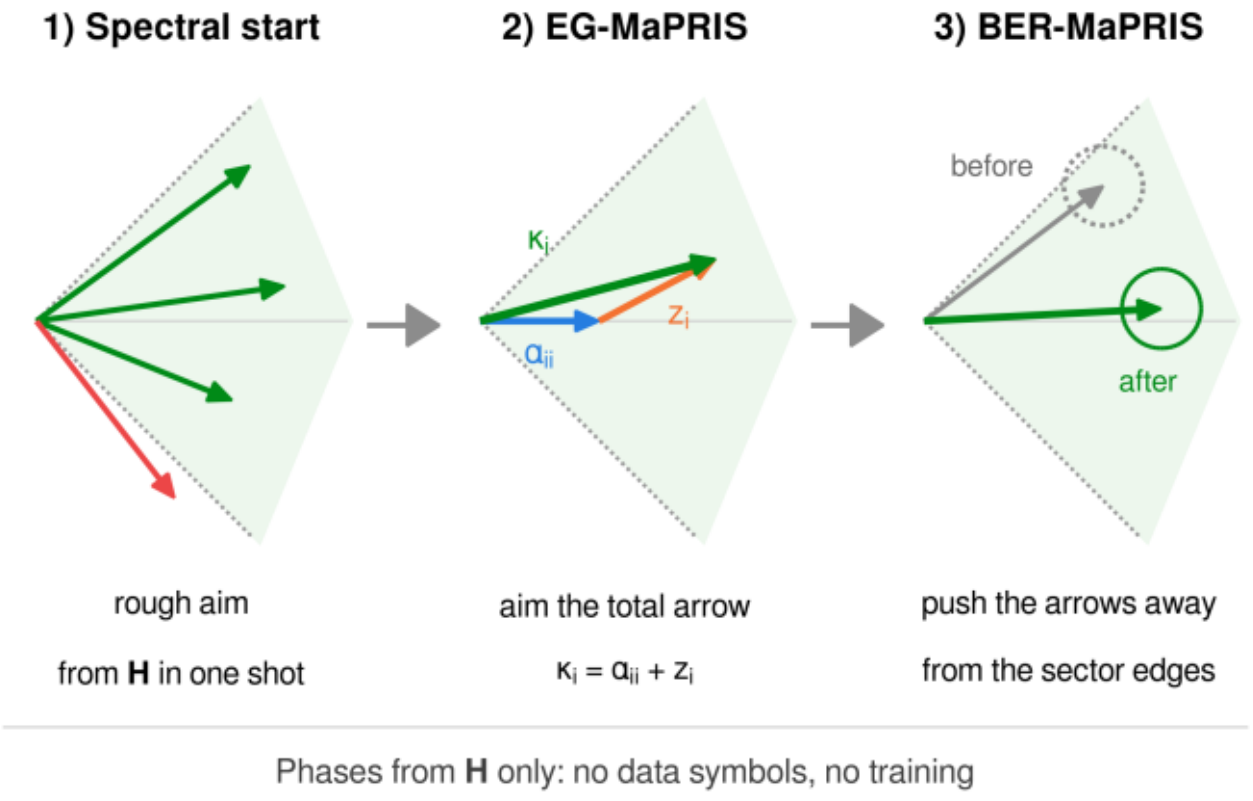

Fig. 1. The detector-aware chain (schematic). Each arrow is the effective gain $\kappa_i$ of one receiver in the frame of its desired symbol; shaded: correct decision sector. 1) The spectral reference aims all gains roughly at once. 2) EG-MaPRIS aligns the total gain $\kappa_i = \alpha_{ii} + z_i$, not the interference $z_i$ alone. 3) BER-MaPRIS moves gains away from the sector edges, so that the noise rarely crosses them. In panel 3, the gray (before) and green (after) arrows show the same receiver. The circles indicate the noise spread and are not to scale.

*Objective.* An exhaustive search over all $2.1 \times 10^6$ configurations of 1,300 channels shows that the global MaPRIS optimum leaves receivers in error even without noise, whereas error-free configurations exist. EG-MaPRIS aligns the complete effective gain at the per-sweep

Z. Uykan is with the College of Engineering and Technology, American University of the Middle East, Kuwait (e-mail: zekeriya.uykan@aum.edu.kw).

complexity of MaPRIS.

*Error analysis.* We give the exact conditional error probabilities, a margin certificate against gain errors and a two-pair example in which no configuration is error-free. We also give the conditional-BER refinement with a numerically stable log-domain evaluation.

*Spectral initialization.* A Hermitian proxy bounds the effective-gain objective from below on a region. Its dominant eigenvector is a phase synchronization of the relative phases requested by the cross links, and its best rounding lies among $N$ candidates (Proposition 3).

*Evaluation.* We compare with power-method, semidefinite and continuous relaxations and 44 neural predictors. We also evaluate imperfect CSI, network size, phase resolution, channel-level reliability and channel aging.

Section II reviews related work, Sections III–VI present the model and the methods, Section VII reports numerical results, Section VIII discusses them and Section IX concludes.

## II. RELATED WORK

*Interference exploitation.* Constructive-interference precoding [1]–[3] pushes every received symbol deeper into its decision region but requires the transmitter to know all data symbols. Recent work lowers its cost with one precoder held over a block of symbols [15] and with separable and dual formulations [16]. Other designs minimize the symbol error probability directly [17], [18]. These are the closest counterparts of our block-constant phases and of BER-MaPRIS. Interference alignment [19] requires several signal dimensions. Surrogate-symbol transmission needs neither shared data nor extra dimensions. Its phase selection is a discrete optimization over a complex-weighted graph [5].

*Spectral and semidefinite relaxations.* Maximizing $\boldsymbol{x}^H \boldsymbol{A}\boldsymbol{x}$ over unit-modulus or discrete-phase vectors is NP-hard in general. Replacing the modulus constraints by one norm constraint gives the dominant eigenvector, whose rounded entries form a spectral solution. Semidefinite relaxation (SDR) with randomized rounding has guarantees for maximum cut [20] and complex quadratic programs [21], [22], and is surveyed in [14], [23]. Angular synchronization [11] estimates phases from noisy pairwise differences by the dominant eigenvector. Its SDR is tight for moderate noise [12], its landscape benign [13], and the generalized and projected power methods converge well [24]–[27]. A Cheeger inequality bounds the frustration of a measurement set [28]. These guarantees assume noisy measurements of a common ground truth, which our cross links are not. Spectral starts followed by local refinement also solve phase retrieval [29]–[31].

In wireless systems, unit-modulus problems arise in reflecting surfaces [32], [33], hybrid beamforming [34], constant-envelope precoding [35] and unimodular code design [36]. For discrete reflecting-surface phases, the optimum follows from a linear search over the phase of the superimposed channel [37], a structure akin to Proposition 3. Majorization–minimization [38], [39] provides the language for bounding surrogate objectives.

*Learning to optimize.* Learned maps from the channel to an optimizer output were proposed for interference management [6]. They were extended by graph neural networks [7], to joint scheduling and beamforming [8] and to reflecting surfaces [40]. Model-based learning and deep unfolding [41], [42] combine learned components with algorithmic structure. The companion work [10] learns the MaPRIS phases with parallel classifiers.

## III. SYSTEM MODEL AND EXACT ERROR PROBABILITIES

### *A. Surrogate-Symbol Transmission and Effective Gain*

We use the model and notation of [4]. The channel from transmitter (tx) $n$ to receiver (rx) $i$ is $\boldsymbol{h}_{in} = \alpha_{in} e^{j\theta_{in}}$, and the phase set $P = \{e^{-j\varphi_k}\}_{k=1}^{K}$ contains $K$ equally spaced phases. Tx $i$ sends the surrogate symbol $\boldsymbol{s}_i^{sur} = e^{j\varphi_{p(i)}^{tx}} = e^{j\varphi_{p(i)}^{rx}} \boldsymbol{s}_i$ instead of its unit-energy $M$-PSK symbol $\boldsymbol{s}_i$. The transmit phases are computed by a central unit from $\mathbf{H}$ and held over a coherence block; the receiver phase $\varphi_{p(i)}^{rx} = \varphi_{p(i)}^{tx} - \angle \boldsymbol{s}_i$ depends on the data. It acts as a rotation key, not as a copy of the data bits (Section VIII-A). After own-link compensation and the receiver rotation, the detector input is [4], [10]

$$\tilde{\tilde{\boldsymbol{s}}}_i = \kappa_i \boldsymbol{s}_i + \tilde{\boldsymbol{n}}_i, \qquad \kappa_i = \alpha_{ii} + |\boldsymbol{I}_i^{sur}| e^{j\boldsymbol{\Xi}_i^{\boldsymbol{eff}}}, \tag{1}$$

where $\boldsymbol{I}_i^{sur} = \sum_{n \neq i} \boldsymbol{s}_n^{sur} \boldsymbol{h}_{in} = |\boldsymbol{I}_i^{sur}| e^{j\vartheta_i}$ is the surrogate CCI, $\boldsymbol{\Xi}_i^{\boldsymbol{eff}} = \vartheta_i - \theta_{ii} - \varphi_{p(i)}^{tx}$ the effective angle, and $\tilde{\boldsymbol{n}}_i$ rotated circular Gaussian noise of power $P_{noise}$. With the phasor vector $\boldsymbol{x}$, $\boldsymbol{x}_n = \boldsymbol{s}_n^{sur}$, and the compensated cross-link matrix $\boldsymbol{G}_{in} = \boldsymbol{h}_{in} e^{-j\theta_{ii}}$ $(n \neq i)$, $\boldsymbol{G}_{ii} = 0$,

$$z_i \triangleq |\boldsymbol{I}_i^{sur}| e^{j\boldsymbol{\Xi}_i^{\boldsymbol{eff}}} = \boldsymbol{x}_i^* (\boldsymbol{G}\boldsymbol{x})_i, \qquad \kappa_i = \alpha_{ii} + z_i. \tag{2}$$

Here $(\boldsymbol{G}\boldsymbol{x})_i = \sum_{n \neq i} \boldsymbol{G}_{in} \boldsymbol{x}_n$ is the $i$th entry of $\boldsymbol{G}\boldsymbol{x}$. The quantity $z_i$ is the interference part of the effective gain, i.e., the phased-and-rotated CCI relative to the desired symbol, $\boldsymbol{I}_i^{ph-r} = z_i \boldsymbol{s}_i$. In the notation of [4, eqs. (46), (47)], the detector input splits into support along the desired symbol and an orthogonal residual:

$$\begin{aligned} \tilde{\tilde{\boldsymbol{s}}}_i = (\alpha_{ii} + \beta_i)\boldsymbol{s}_i + \boldsymbol{I}_i^{\boldsymbol{other}} + \tilde{\boldsymbol{n}}_i, \quad \beta_i \\ = \mathrm{Re}\{z_i\}, \quad \boldsymbol{I}_i^{\boldsymbol{other}} = j\,\mathrm{Im}\{z_i\}\,\boldsymbol{s}_i. \end{aligned} \tag{3}$$

Here $\beta_i = |\boldsymbol{I}_i^{sur}| \cos \boldsymbol{\Xi}_i^{\boldsymbol{eff}}$ is the interference support, and $|\boldsymbol{I}_i^{\boldsymbol{other}}| = |\boldsymbol{I}_i^{sur}| |\sin \boldsymbol{\Xi}_i^{\boldsymbol{eff}}|$. The residual is not neglected: (1) contains it through $\mathrm{Im}\{z_i\}$, and the margin (4) below subtracts it. Fig. 2 shows the decomposition. Multiplying every phasor by the same element of $P$ leaves every $\kappa_i$ unchanged [10], so the $K^N$ configurations form $K^{N-1}$ equivalence classes. For quadrature phase-shift keying (QPSK) with offset $\pi/4$, the noise-free decision of rx $i$ is correct if and only if [10]

$$\mu_i = \mathrm{Re}\{\kappa_i\} - |\mathrm{Im}\{\kappa_i\}| > 0, \tag{4}$$

i.e., if $|\arg \kappa_i| < \pi/4$. We call $\mu_i$ the margin of rx $i$ and the fraction of receivers with $\mu_i \leq 0$ the noise-free SER. A zero margin places $\kappa_i$ on a decision boundary, where the noise-free decision depends on the tie rule of the detector; we count it conservatively as an error. It has probability zero for continuously distributed channels, and at any positive noise power (5) below applies without tie rule.

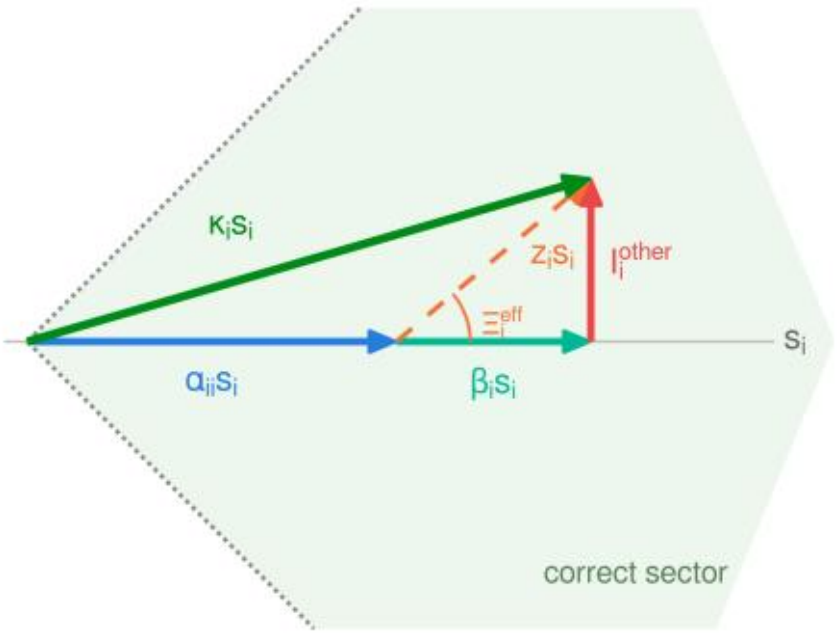

Fig. 2. Decomposition (3) of the detector input in the frame of the desired symbol $\boldsymbol{s}_i$ (schematic). The own link $\alpha_{ii}\boldsymbol{s}_i$ and the interference support $\beta_i\boldsymbol{s}_i$ point along $\boldsymbol{s}_i$. The residual $\boldsymbol{I}_i^{other}$ is orthogonal to it. Together they give $\kappa_i\boldsymbol{s}_i$. The interference $z_i\boldsymbol{s}_i = \boldsymbol{I}_i^{ph-r}$ (dashed) makes the effective angle $\boldsymbol{\Xi}_i^{eff}$ with $\boldsymbol{s}_i$. Shaded: correct QPSK decision sector.

### *B. Exact Conditional Error Probabilities*

**Lemma 1:** *For Gray-mapped QPSK with offset $\pi/4$ and the sector detector, let $q_i^{\pm} = Q\left((\mathrm{Re}\{\kappa_i\} \pm \mathrm{Im}\{\kappa_i\})/\sqrt{P_{noise}}\right)$, with $Q$ the Gaussian tail function. Given $\mathbf{H}$ and the phases, the bit and symbol error probabilities of rx $i$ are*

$$P_{b,i} = 1/2\,(q_i^+ + q_i^-), \qquad P_{s,i} = q_i^+ + q_i^- - q_i^+ q_i^-. \quad (5)$$

*Proof:* By the symmetry of QPSK, it suffices to take $\boldsymbol{s}_i = e^{j\pi/4}$. The two Gray-mapped bits are decided by the signs of the real and imaginary parts of the detector input, whose means are $(\mathrm{Re}\{\kappa_i\} \mp \mathrm{Im}\{\kappa_i\})/\sqrt{2}$ and whose noise components are independent with variance $P_{noise}/2$. Each bit is therefore in error with probability $q_i^{\mp}$, independently of the other, and a symbol error occurs if either bit is in error. ■

The smaller of the two arguments is $\mu_i/\sqrt{P_{noise}}$. Hence $P_{s,i} \to 0$ as $P_{noise} \to 0$ if $\mu_i > 0$, whereas $P_{s,i} \geq 1/2$ for every $P_{noise}$ if $\mu_i < 0$: receivers outside their sector form an error floor that no signal-to-noise ratio (SNR) removes. Averaging (5) over the receivers and channels gives the network bit error rate (BER) and SER without drawing symbols or noise. This makes very small error rates measurable and separates the phase selection from the noise. It removes the sampling variance of symbols and noise, not that of the finite channel sample, which Section VII-F quantifies. The margin also certifies robustness to errors in the gain itself.

**Corollary 1:** *For a perturbation $e_i$ of the effective gain, $\mu_i(\kappa_i + e_i) \geq \mu_i(\kappa_i) - |\mathrm{Re}\{e_i\}| - |\mathrm{Im}\{e_i\}| \geq \mu_i(\kappa_i) - \sqrt{2}|e_i|$. Hence, if $|e_i| \leq \epsilon_i$ and $m_i = \mu_i - \sqrt{2}\epsilon_i > 0$, the noise-free decision is correct and $P_{b,i} \leq Q\left(m_i/\sqrt{P_{noise}}\right)$, $P_{s,i} \leq 2Q\left(m_i/\sqrt{P_{noise}}\right)$.*

*Proof:* $\mathrm{Re}\{\kappa_i + e_i\} \geq \mathrm{Re}\{\kappa_i\} - |\mathrm{Re}\{e_i\}|$ and $|\mathrm{Im}\{\kappa_i + e_i\}| \leq |\mathrm{Im}\{\kappa_i\}| + |\mathrm{Im}\{e_i\}|$; the second inequality is $|a| + |b| \leq \sqrt{2}\sqrt{a^2 + b^2}$. Both arguments in (5) are at least the margin, which gives the bounds. ■

Corollary 1 links the margins created by the phase selection to robustness against imperfect channel knowledge (Section VII-G).

### *C. MaPRIS*

MaPRIS maximizes [4, eq. (34)]

$$J_{MaPRIS}(\boldsymbol{x}) = \sum_{i=1}^{N} \cos \boldsymbol{\Xi}_i^{eff} = \sum_{i=1}^{N} \frac{\mathrm{Re}\{z_i\}}{|z_i|} \quad (6)$$

by coordinate ascent. A term with $z_i = 0$ (in (7) below, $\kappa_i = 0$), where the cosine is undefined, is set to zero. The implementation achieves this by flooring the denominators of (6) and (7) at $10^{-12}$. Lemma 2 below concerns the cost without this floor, which only matters at $\kappa_i = 0$. For each tx in turn, the phase in $P$ that maximizes the network-wide cost is chosen. An update is accepted if it increases the cost by more than $10^{-10}$, until a sweep changes nothing [4, Table 4]. A candidate update of tx $n$ changes $(\boldsymbol{G}\boldsymbol{x})_i$ by one column of $\boldsymbol{G}$, so one sweep evaluates $NK$ candidates at $O(N)$ operations each, $O(N^2K)$ in total. MaPRIS is the asynchronous dynamics of a complex-valued Hopfield network [5]: each tx moves to its best phase given the others.

## IV. EFFECTIVE-GAIN ALIGNMENT

### *A. Limits of the MaPRIS Objective*

The cost (6) does not depend on $\alpha_{ii}$. Fig. 3 illustrates the consequence for two receivers with the same effective angle and interference magnitude, and hence the same MaPRIS term. A receiver with a strong own link keeps $\kappa_i$ well inside its sector; a receiver with a weak own link loses it. MaPRIS weights both equally and cannot trade a slightly larger angle at the strong receiver for a smaller one at the weak receiver.

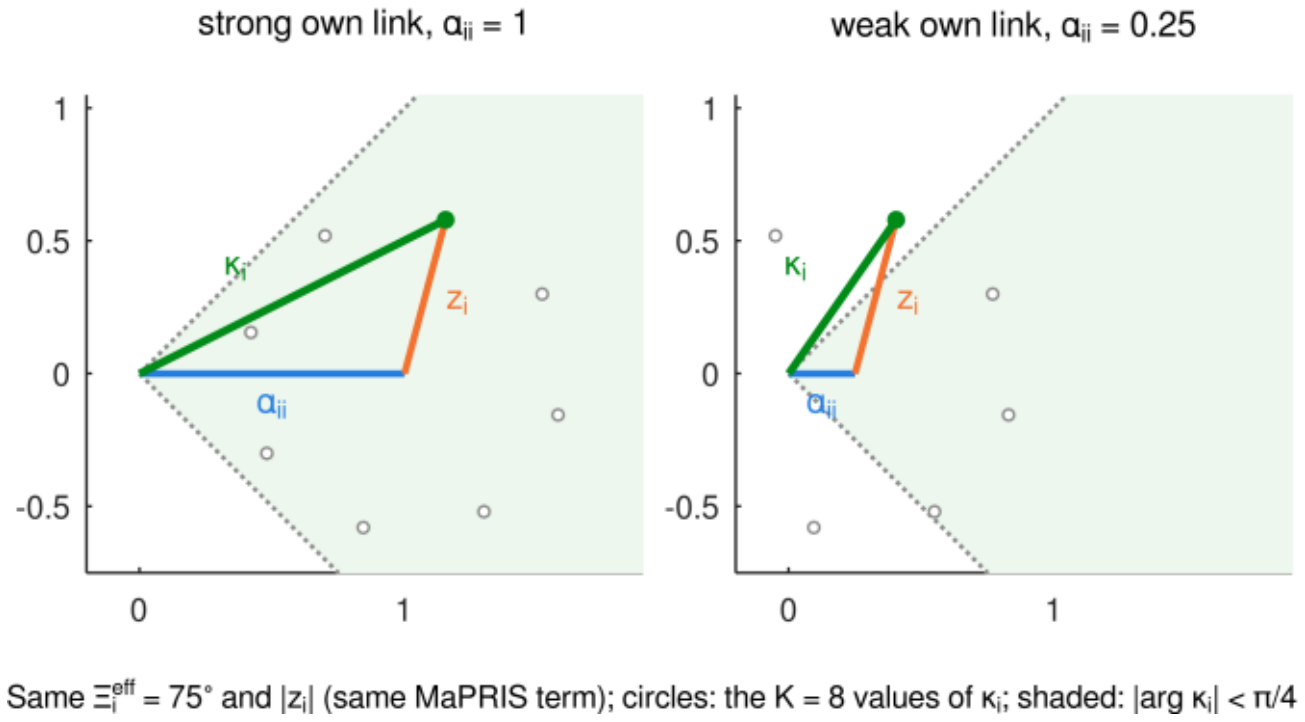

Fig. 3. Detector geometry of (2): $\kappa_i = \alpha_{ii} + z_i$ for two receivers with the same $\boldsymbol{\Xi}_i^{eff} = 75°$ and $|z_i| = 0.6$. The circles show the $K = 8$ values of $\kappa_i$ (on a circle of radius $|z_i|$ around $\alpha_{ii}$) reachable by the phase of tx $i$ alone; the shaded region is the correct-decision sector of (4).

To quantify this limitation, we enumerated all $K^{N-1} = 2{,}097{,}152$ classes for 1,300 test channels (Table I). At medium CCI, the global maximizer of $J_{MaPRIS}$ places $\kappa_i$ outside the correct sector at 16 of 8,000 receivers (SER $2.1 \times 10^{-3}$). Yet every channel has configurations without noise-free errors: 21% of all classes at medium and 2.4% at high CCI on average, and at least 0.6% and 0.09% per channel. Their $J_{MaPRIS}$ is much lower: 0.654 and 0.797 per receiver for the error-free configuration with the largest minimum margin, against 0.934 and 0.935. The global maximizers of $J_{EG}$ (Section IV-B) and of the conditional BER (Section IV-D) have no noise-free error at either level. The latter search needs log-domain arithmetic, because $Q(t)$ underflows to zero for $t$ beyond about 37.7 in double precision. We rank the classes by $\log \frac{1}{N} \sum_i P_{b,i}$, with $\log Q(t) = -\log 2 - t^2/2 + \operatorname{logerfcx}(t/\sqrt{2})$ and log-sum-exp over the receivers. In every channel, its maximizer was the error-free configuration with the largest minimum margin; this is an empirical finding, not a general equivalence. The three objectives thus select very different configurations, and the objective, rather than the search, limits MaPRIS. EG-MaPRIS from the spectral reference of Section V reaches the global maximum of $J_{EG}$ in only 1.7% of the medium-CCI channels. Its solution is nevertheless better than all but 0.005% of the classes (median) and nearly as good in conditional SER ($8.2 \times 10^{-6}$ against $6.8 \times 10^{-6}$).

TABLE I
Exhaustive search over all $8^7$ classes of 1,000 medium-CCI and 300 high-CCI test channels: global maximizers of the objectives and results of the searches. NF: receivers with $\mu_i \leq 0$ (of 8,000 and 2,400); cond. SER: eq. (4) at the nominal noise power; $J_{BER}$ ranked and evaluated in log-domain arithmetic (see text); fewest noise-free errors: ties broken by the largest minimum margin

| **Configuration** | **NF med.** | **cond. SER med.** | $J_{MaPRIS}/N$ **med.** | **NF high** | **cond. SER high** |
|---|---|---|---|---|---|
| Global max. of $J_{MaPRIS}$ | 16 | 0.0021 | 0.934 | 14 | 0.0058 |
| MaPRIS from unity | 172 | 0.022 | 0.820 | 130 | 0.055 |
| MaPRIS, 20 starts | 20 | 0.0026 | 0.926 | 18 | 0.0075 |
| Global max. of $J_{EG}$ | 0 | $6.8 \times 10^{-6}$ | 0.385 | 0 | $2.0 \times 10^{-6}$ |
| Global max. of $J_{BER}$ (log domain) | 0 | $1.5 \times 10^{-260}$ | 0.654 | 0 | $1.0 \times 10^{-386}$ |
| Fewest noise-free errors | 0 | $1.5 \times 10^{-260}$ | 0.654 | 0 | $1.0 \times 10^{-386}$ |
| EG-MaPRIS from $\boldsymbol{u}^{\kappa}$ | 0 | $8.2 \times 10^{-6}$ | 0.618 | 1 | $6.8 \times 10^{-4}$ |
| EG-MaPRIS, 20 starts | 0 | $2.0 \times 10^{-6}$ | 0.471 | 0 | $2.1 \times 10^{-5}$ |
| EG-MaPRIS from $\boldsymbol{u}^{\kappa}$ + BER-MaPRIS | 0 | $4.8 \times 10^{-15}$ | 0.618 | 0 | $1.0 \times 10^{-14}$ |

### *B. EG-MaPRIS*

By (1), the detector sees the angle of the complete gain $\kappa_i$, and by (4) its noise-free decision depends on that angle only. We therefore align $\kappa_i$ itself:

$$J_{EG}(\boldsymbol{x}) = \sum_{i=1}^{N} \cos(\arg \kappa_i) = \sum_{i=1}^{N} \frac{\alpha_{ii} + \mathrm{Re}\{z_i\}}{|\alpha_{ii} + z_i|}. \tag{7}$$

EG-MaPRIS is the coordinate ascent of MaPRIS applied to (7).

**Proposition 1:** *(i)* $J_{EG}$ *depends on* $\mathbf{H}$ *and the transmit phases only and is invariant to a common rotation. (ii) EG-MaPRIS increases* $J_{EG}$ *at every accepted update and terminates after finitely many sweeps at a configuration that no single-phase change improves by more than the tolerance. This is a local, not necessarily a global, maximum. (iii) A sweep costs* $O(N^2K)$*, the order of MaPRIS. (iv) If* $\alpha_{ii} = 0$*, the* $i$*th term of* (7) *equals that of* (6)*; if all own links are blocked, EG-MaPRIS coincides with MaPRIS. (v) For* $|\arg \kappa_i| \leq 3\pi/4$*, the term* $\cos(\arg \kappa_i)$ *and the normalized margin* $\mu_i/|\kappa_i| = \sqrt{2}\cos(|\arg \kappa_i| + \pi/4)$ *are both decreasing in* $|\arg \kappa_i|$*.*

*Proof:* (i) follows from (2), since $z_i$ is invariant to $\boldsymbol{x} \rightarrow c\boldsymbol{x}$, $|c| = 1$. (ii) Each accepted update increases the cost by more than $10^{-10}$, and the cost is bounded by $N$; hence the number of accepted updates is finite. (iii) As for MaPRIS, a candidate changes $(\boldsymbol{G}\boldsymbol{x})_i$ by one column of $\boldsymbol{G}$. (iv) and (v) are immediate. ■

By (v), the two costs rank the phases of a receiver alike as long as its gain is not far outside its sector. Explicitly margin-based costs, such as the sum of $\min(\mu_i/|\kappa_i|, 0)$ or the minimum normalized margin, gave similar error rates in our experiments; we retain the smooth form (7). EG-MaPRIS keeps the structure of MaPRIS: a central unit, the channel matrix, and the same updates; only the cost evaluated for each candidate changes. The order of complexity is the same, but the wall-clock time per sweep and the number of sweeps differ slightly (Section VII-I).

### *C. Joint Feasibility*

Changing the phase of tx $i$ rotates $z_i$ in steps of $2\pi/K$ without changing $|z_i|$ [10], so one of these phases gives $\left|\boldsymbol{\Xi}_i^{\boldsymbol{eff}}\right| \leq \pi/K$. For $K \geq 4$ and $\alpha_{ii} > 0$, adding the positive real $\alpha_{ii}$ strictly reduces the angle, so $|\arg \kappa_i| < \pi/4$ and $\mu_i > 0$, also when $z_i = 0$. For a blocked own link, $K > 4$ and $z_i \neq 0$ suffice, whereas $K = 4$ can leave a boundary tie. Every receiver can therefore be served on its own. Serving all receivers at once is a different matter.

**Proposition 2:** *There are channels in which no configuration gives* $\mu_i > 0$ *for all* $i$*.*

*Proof:* Take two pairs with $\boldsymbol{G}_{12} = 1$, $\boldsymbol{G}_{21} = -1$ and $\alpha_{11} = \alpha_{22} = \alpha < 1$. For the relative phase $\Delta = \angle \boldsymbol{x}_2 - \angle \boldsymbol{x}_1$, $z_1 = e^{j\Delta}$ and $z_2 = -e^{-j\Delta}$, so $\mu_1 = \alpha + \cos\Delta - |\sin\Delta|$ and $\mu_2 = \alpha - \cos\Delta - |\sin\Delta|$. Hence $\min(\mu_1, \mu_2) = \alpha - |\cos\Delta| - |\sin\Delta| \leq \alpha - 1 < 0$ for every $\Delta$: at least one receiver is outside its sector in every configuration, also with continuous phases. ■

The smaller margin is at most $\alpha - 1 < 0$ uniformly in $\Delta$, a deficit bounded away from zero; the infeasibility therefore persists under small perturbations of the channel, including weak additional cross links. Such channels form an open set and therefore have positive probability under Rayleigh fading, however small. Proposition 2 rules out a universal zero error floor; the exhaustive search shows only that such channels are rare in our samples (Table I).

### *D. Conditional-BER Refinement*

Since (5) depends only on $\mathbf{H}$, the phases and $P_{noise}$, the network-average conditional BER

$$J_{BER}(\boldsymbol{x}) = -\frac{1}{N} \sum_{i=1}^{N} P_{b,i} \tag{8}$$

can itself serve as the cost of the same coordinate ascent; we call the resulting search BER-MaPRIS. Accepted updates never increase the conditional BER at the assumed noise power, at the same $O(N^2K)$ per sweep. The cost is nearly flat for receivers with large margins and nearly constant for receivers far outside their sector. It is therefore a poor guide from a poor start but a sharp final criterion, and we use it for one sweep after converged EG-MaPRIS. The two costs measure different things. The gains $\kappa_A = 0.01$ and $\kappa_B = 1 + j0.3$ have EG terms 1 and 0.958, so that (7) prefers $\kappa_A$. Yet their margins are 0.01 and 0.70, and (5) gives $P_b = 0.20$ and $10^{-754.8}$ at the nominal noise power. The angle decides whether a receiver is in its sector, the amplitude how far inside. Because the cost is so flat, we resolve candidate differences below $10^{-14}$ to the lowest phase index and accept an update only if it lowers $\sum_i P_{b,i}$ by more than $10^{-10}$. BER-MaPRIS is thus a tolerance-limited local search without global optimality. A sweep takes 1.2 times as long as an EG-MaPRIS sweep in our implementation.

## V. SPECTRAL INITIALIZATION

### *A. Hermitian Proxy and Minorant*

The total interference support $\sum_i \mathrm{Re}\{z_i\} = \mathrm{Re}\{\boldsymbol{x}^H \boldsymbol{G}\boldsymbol{x}\}$ is a Hermitian quadratic form in the phasor vector. Both (6) and (7), however, normalize each receiver separately, by $|z_i|$ or $|\kappa_i|$, which depend on $\boldsymbol{x}$. Replacing them by the configuration-independent upper bound $|\kappa_i| \leq \alpha_{ii} + \sum_m |\boldsymbol{G}_{im}|$ gives the quadratic proxy

$$\boldsymbol{B}_{in} = \frac{\boldsymbol{G}_{in}}{D_i}, \quad D_i = w\,\alpha_{ii} + \sum_m |\boldsymbol{G}_{im}|, \quad \boldsymbol{A} = \boldsymbol{B} + \boldsymbol{B}^H, \tag{9}$$

with $\mathrm{Re}\{\boldsymbol{x}^H \boldsymbol{B}\boldsymbol{x}\} = \frac{1}{2}\boldsymbol{x}^H \boldsymbol{A}\boldsymbol{x}$. With $w = 0$, the proxy targets $J_{MaPRIS}$; with $w > 0$, it targets $J_{EG}$.

**Lemma 2:** *Let $w \geq 1$ and $D_i > 0$ for all $i$. For every configuration with $\kappa_i \neq 0$ and $\mathrm{Re}\{\kappa_i\} \geq 0$ for all $i$,*

$$J_{EG}(\boldsymbol{x}) \geq \sum_{i=1}^{N} \frac{\alpha_{ii}}{D_i} + \frac{1}{2}\boldsymbol{x}^H \boldsymbol{A}\boldsymbol{x}, \tag{10}$$

*and the right-hand side is at most $\sum_i \alpha_{ii}/D_i + \frac{N}{2}\lambda_{\max}(\boldsymbol{A})$.*

*Proof:* For $w \geq 1$, $|\kappa_i| \leq \alpha_{ii} + |z_i| \leq \alpha_{ii} + \sum_m |\boldsymbol{G}_{im}| \leq D_i$. If $\mathrm{Re}\{\kappa_i\} \geq 0$, then $\mathrm{Re}\{\kappa_i\}/|\kappa_i| \geq \mathrm{Re}\{\kappa_i\}/D_i = \alpha_{ii}/D_i + \mathrm{Re}\{z_i\}/D_i$. Summing over $i$ and using $\sum_i \mathrm{Re}\{z_i\}/D_i = \mathrm{Re}\{\boldsymbol{x}^H \boldsymbol{B}\boldsymbol{x}\}$ gives (10); the bound follows from the Rayleigh–Ritz theorem with $\|\boldsymbol{x}\|^2 = N$. ■

$D_i > 0$ fails only for a receiver that receives nothing; such a row is excluded. The bound is regional: it holds where no effective gain points backwards and implies no global optimality. Unlike a majorization–minimization surrogate [38], [39], it need not touch $J_{EG}$ at the current configuration, so it implies no monotone ascent. On 500 test channels, the proxy and $J_{EG}$ had a mean Spearman rank correlation of 0.64 at medium and 0.77 at high CCI over random configurations. Relaxing $|\boldsymbol{x}_n| = 1$ to $\|\boldsymbol{x}\|^2 = N$, the proxy is maximized by the dominant eigenvector $\boldsymbol{v}$ of $\boldsymbol{A}$. We use $w = 2$, selected on validation channels (Section VII-C).

### *B. Synchronization Interpretation*

Rx $i$ is best served when $z_i$ is real and positive. Each cross link $(i, n)$ thus *requests* the relative phase $\angle\boldsymbol{x}_n - \angle\boldsymbol{x}_i = -\angle\boldsymbol{G}_{in}$ with weight $|\boldsymbol{G}_{in}|/D_i$. The entry

$$\boldsymbol{A}_{in} = \frac{|\boldsymbol{G}_{in}|}{D_i} e^{j\angle\boldsymbol{G}_{in}} + \frac{|\boldsymbol{G}_{ni}|}{D_n} e^{-j\angle\boldsymbol{G}_{ni}} \tag{11}$$

is the weighted sum of the requests of both directions of the pair $(i, n)$, and $\frac{1}{2}\boldsymbol{x}^H \boldsymbol{A}\boldsymbol{x} = \sum_{i<n} \mathrm{Re}\{\boldsymbol{x}_i^* \boldsymbol{A}_{in}\boldsymbol{x}_n\}$ counts how well all requests are met. This is the objective of angular synchronization [11], with measured offsets replaced by requested ones. The two directions of a pair, however, come from independent channels and generally disagree, so that the requests are frustrated [28]. We measure how much of the relaxation survives the rounding by the rounding efficiency $\eta = \boldsymbol{u}^H \boldsymbol{A}\boldsymbol{u}/(N\lambda_{\max}) \leq 1$. It is 0.80 on average for the spectral reference at both levels.

### *C. Rotation-Optimized Rounding*

Rounding $e^{j\psi}\boldsymbol{v}_n$ to the nearest phase of $P$ gives a configuration $\boldsymbol{u}(\psi)$. The phase $\psi$ of an eigenvector is arbitrary, but $\boldsymbol{u}(\psi)$ depends on it by more than a common rotation, so fixing it, e.g., by making $\boldsymbol{v}_1$ real, is a guess.

**Proposition 3:** *Let every entry of $\boldsymbol{v}$ be nonzero and resolve nearest-phase ties always towards the same angular side. As $\psi$ ranges over $0 \leq \psi < 2\pi$, $\boldsymbol{u}(\psi)$ takes at most $N$ distinct values up to a common rotation by a multiple of $2\pi/K$. They are attained at the midpoints of the at most $N$ arcs of $0 \leq \psi < 2\pi/K$ delimited by $\psi_n = \pi/K - \angle\boldsymbol{v}_n$ (mod $2\pi/K$).*

*Proof:* Take the phases of $P$ at the multiples of $2\pi/K$; a common offset of $P$ shifts every $\psi_n$ equally. The rounding of entry $n$ changes only when $\angle\boldsymbol{v}_n + \psi$ crosses a decision boundary of $P$, an odd multiple of $\pi/K$, i.e., at $\psi \equiv \psi_n$ modulo $2\pi/K$. Between consecutive breakpoints no entry changes, and a shift by $2\pi/K$ rotates all rounded phases by one step of $P$, which leaves every $\kappa_i$ unchanged. ■

Zero entries and exact boundary ties occur with probability zero for continuously distributed channels. A repeated dominant eigenvalue makes $\boldsymbol{v}$ itself ambiguous, and Proposition 3 then optimizes the rounding of the chosen representative. Evaluating the $N$ candidates costs $O(N^3)$, the order of the eigendecomposition. Proposition 3 applies to any complex vector; we also use it to round SDR samples and continuous solutions (Section VII-D). The resulting reference is $\boldsymbol{u}^\star$ for $w = 0$ (selected by $J_{MaPRIS}$) and $\boldsymbol{u}^\kappa$ for $w = 2$ (selected by $J_{EG}$). Fixing $\psi = -\angle\boldsymbol{v}_1$ with $w = 0$ gives $\boldsymbol{u}^1$, the reference of [10].

### *D. Why the Spectral Reference Works*

The strength of $\boldsymbol{u}^\kappa$ has four sources. The eigenvector sees every pair from both directions, (11). The row weight $\sum_n |\boldsymbol{B}_{in}| = S_i/(w\alpha_{ii} + S_i)$, $S_i = \sum_n |\boldsymbol{G}_{in}|$, discounts receivers whose own link already keeps $|\mathrm{arg}\kappa_i|$ small. Lemma 2 motivates the maximizer as a start, and Proposition 3 removes the arbitrariness of the rounding. The reference need not be the optimum, only lie in the basin of a good one: it agrees with converged EG-MaPRIS in 68% of the phases on average.

## VI. LEARNED INITIALIZATIONS

For comparison, we trained the predictors of [10] and residual variants, which predict for each tx the correction of a teacher configuration relative to a reference. The teacher is first rotated to the equivalent configuration closest to the reference in Hamming distance. Each tx has its own network with two hidden layers of 16 rectified linear units on 73 features of the row-normalized $\boldsymbol{G}$ [10]. We trained 44 network banks on 55,000 channels, with 3,000 validation channels. They comprise multilayer perceptrons (MLPs) and convolutional networks, direct and residual on $\boldsymbol{u}^1$, $\boldsymbol{u}^\star$ or $\boldsymbol{u}^\kappa$, with MaPRIS and EG-MaPRIS teachers.

## VII. NUMERICAL RESULTS

### *A. Setup*

We use the two interference levels of [4] with its calibrated parameters: $N = K = 8$, QPSK with offset $\pi/4$, $\boldsymbol{h}_{ii} \sim \mathcal{CN}(0,1)$ and $P_{noise} = \sqrt{2} \times 10^{-4} \approx 1.41 \times 10^{-4}$. This is an SNR of 38.5 dB per unit-energy symbol, with per-dimension noise standard deviation $\sigma = \sqrt{P_{noise}/2} = 0.0084$. The cross links are $\mathcal{CN}(0,0.04)$ at medium CCI (signal-to-interference ratio, SIR, 5.5 dB) and $\mathcal{CN}(0, 10^{-0.8})$ at high CCI (SIR $-0.5$ dB). Each level uses 10,000 test channels with 17 symbols per transmitter ($1.36 \times 10^6$ decisions), disjoint from the training and validation channels. Error rates are Gray-mapped Monte Carlo counts unless stated otherwise; Lemma 1 gives the conditional values. The independent sampling unit is the channel, not the decision (Section VII-F). Baselines are the traditional receiver without phase selection, the MiPIP algorithm of [4] and MaPRIS. Multi-start searches keep the best of unity, spectral and random starts. Times are medians of single-channel calls on one CPU core and are meaningful only relative to each other. All results were reproduced by an independent GNU Octave implementation; code, seeds and trained networks are available from the author.

### *B. Objective and Initialization*

Table II and Fig. 4 compare initializations and refinements. From the same unity-phase start, EG-MaPRIS reduces the SER of MaPRIS from 0.0222 to $3.6 \times 10^{-4}$, a factor of 62. From $\boldsymbol{u}^\kappa$, one sweep gives $2.5 \times 10^{-5}$, and convergence after 2.5 sweeps on average leaves no noise-free error among the 80,000 receivers. The eleven remaining errors are noise events at receivers with small margins. Every MaPRIS curve in Fig. 4 levels off between 0.007 and 0.022, whereas every EG-MaPRIS curve falls by two to three decades within two sweeps. At high CCI, the ranking is the same: EG-MaPRIS from $\boldsymbol{u}^\kappa$ lowers the SER of MaPRIS from $\boldsymbol{u}^\star$ from 0.021 to $7.5 \times 10^{-4}$, and 20 starts reach $8.1 \times 10^{-6}$. There, almost all remaining single-start errors are noise-free, i.e., they stem from local optima of the search.

TABLE II
SER and Gray-mapped BER at medium and high CCI ($1.36 \times 10^6$ decisions per scenario); sw.: mean number of sweeps; residual MLP: seed 1 of 3; –: not evaluated (networks trained at medium CCI)

| Initialization + refinement | sw. | SER medium | BER medium | SER high | BER high |
| --- | --- | --- | --- | --- | --- |
| Traditional receiver | – | 0.18 | 0.100 | 0.38 | 0.22 |
| MiPIP [4] | 3.5 | 0.050 | 0.028 | 0.15 | 0.082 |
| Unity + MaPRIS [4] | 3.5 | 0.022 | 0.012 | 0.050 | 0.027 |
| $\boldsymbol{u}^1$, no search | 0 | 0.023 | 0.012 | 0.063 | 0.033 |
| $\boldsymbol{u}^\star$, no search | 0 | 0.016 | 0.0085 | 0.045 | 0.024 |
| Residual MLP on $\boldsymbol{u}^\star$ | 0 | 0.010 | 0.0053 | – | – |
| $\boldsymbol{u}^\star$ + MaPRIS | 2.3 | 0.0084 | 0.0042 | 0.021 | 0.011 |
| 20 starts + MaPRIS | – | 0.0021 | 0.0010 | 0.0053 | 0.0027 |
| $\boldsymbol{u}^\kappa$, no search | 0 | 0.0030 | 0.0015 | 0.023 | 0.011 |
| Unity + EG-MaPRIS | 3.0 | $3.6 \times 10^{-4}$ | $1.8 \times 10^{-4}$ | 0.0069 | 0.0035 |
| $\boldsymbol{u}^1$ + EG-MaPRIS, 1 sweep | 1.0 | $2.1 \times 10^{-4}$ | $1.1 \times 10^{-4}$ | 0.0046 | 0.0023 |
| $\boldsymbol{u}^\kappa$ + EG-MaPRIS, 1 sweep | 1.0 | $2.5 \times 10^{-5}$ | $1.2 \times 10^{-5}$ | 0.0022 | 0.0011 |
| $\boldsymbol{u}^\kappa$ + EG-MaPRIS | 2.5 | $8.1 \times 10^{-6}$ | $4.0 \times 10^{-6}$ | $7.5 \times 10^{-4}$ | $3.8 \times 10^{-4}$ |
| 20 starts + EG-MaPRIS | – | $1.0 \times 10^{-5}$ | $5.5 \times 10^{-6}$ | $8.1 \times 10^{-6}$ | $4.0 \times 10^{-6}$ |
| $\boldsymbol{u}^\kappa$ + EG-MaPRIS + 1 BER sweep | 3.5 | 0 | 0 | $8.9 \times 10^{-5}$ | $4.5 \times 10^{-5}$ |

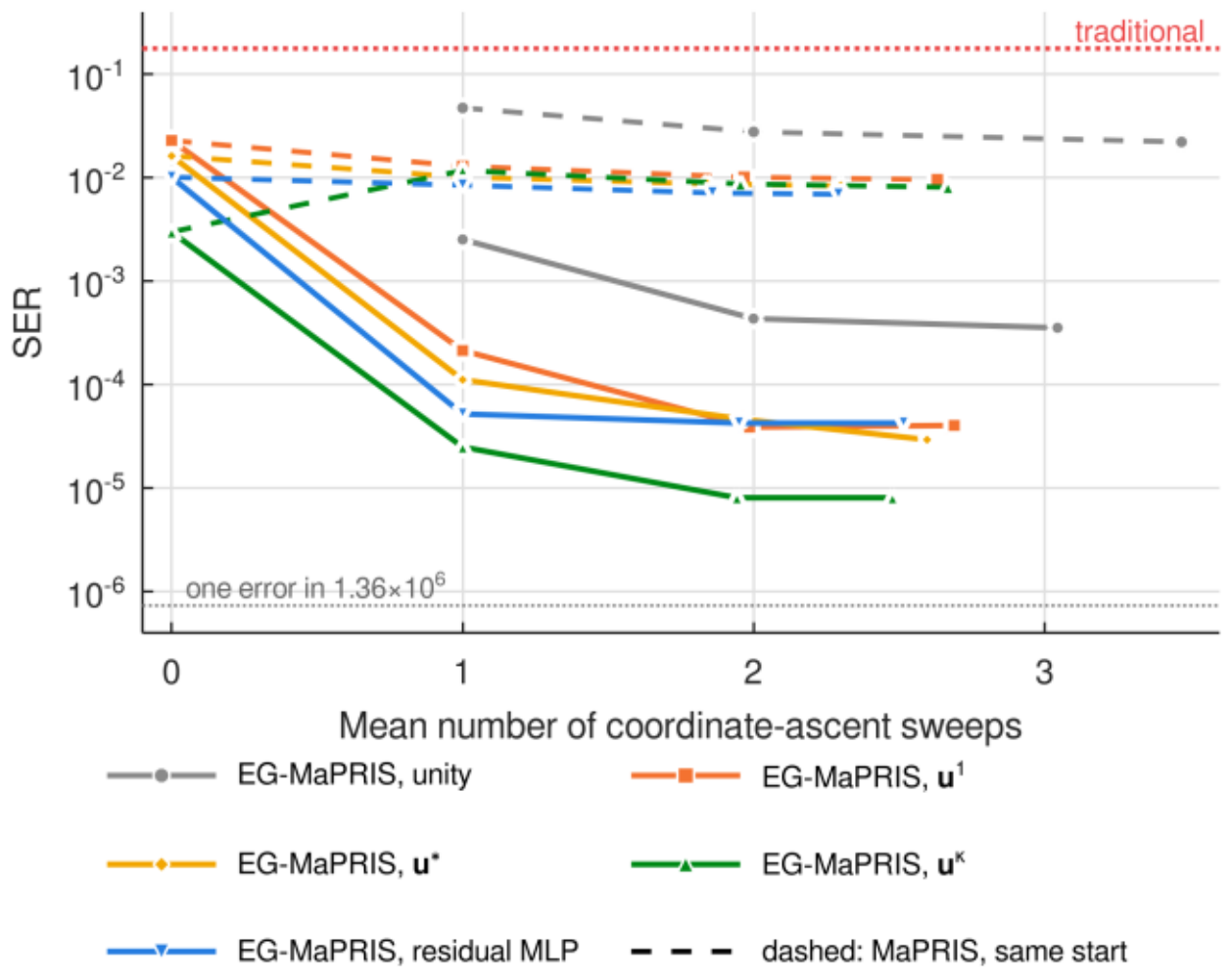

Fig. 4. SER versus the mean number of sweeps (0, 1, 2 and convergence) for five initializations, with EG-MaPRIS (solid) and MaPRIS (dashed) refinement. The residual MLP is the best MaPRIS-based predictor ($\boldsymbol{u}^\star$ reference, 20-start MaPRIS teacher).

### *C. Components of the Spectral Reference*

Table III separates the ingredients of Section V. Without any search, $\boldsymbol{u}^1$ already matches converged MaPRIS from unity phases (0.0229 versus 0.0222). The rotation of Proposition 3, its selection by $J_{EG}$ and the weight $w = 2$ contribute factors of 1.4, 2.1 and 2.6, a factor of 7.6 overall. The reference also places EG-MaPRIS in a better basin: one sweep reaches $2.5 \times 10^{-3}$ from unity phases and $2.5 \times 10^{-5}$ from $\boldsymbol{u}^\kappa$.

TABLE III
Components of the spectral reference: SER without search (0) and after one EG-MaPRIS sweep (1)

| Reference | medium, 0 | medium, 1 | high, 0 | high, 1 |
|---|---|---|---|---|
| $w = 0, \psi = -\angle \boldsymbol{v}_1$ ($\boldsymbol{u}^1$) | 0.023 | $2.1 \times 10^{-4}$ | 0.063 | 0.0046 |
| $w = 0$, Prop. 3 by $J_{MaPRIS}$ ($\boldsymbol{u}^\star$) | 0.016 | $1.1 \times 10^{-4}$ | 0.045 | 0.0032 |
| $w = 0$, Prop. 3 by $J_{EG}$ | 0.0077 | $1.1 \times 10^{-4}$ | 0.028 | 0.0026 |
| $w = 2, \psi = -\angle \boldsymbol{v}_1$ | 0.011 | $7.6 \times 10^{-5}$ | 0.053 | 0.0032 |
| $w = 2$, Prop. 3 by $J_{EG}$ ($\boldsymbol{u}^\kappa$) | 0.0030 | $2.5 \times 10^{-5}$ | 0.023 | 0.0022 |

The weight $w$ was chosen on 5,000 independent validation channels per level. Every $w$ between 1.5 and 4 was within a factor of 1.6 of the best value at both levels, so $w = 2$ is a robust choice rather than a tuned optimum. The noise-free errors of $\boldsymbol{u}^\kappa$ concentrate in channels with low rounding efficiency $\eta$: from the least to the most efficient quintile, its noise-free SER falls from $6.4 \times 10^{-3}$ to $9.4 \times 10^{-4}$ at medium CCI. This is consistent with, but not a proof of, the frustration picture of synchronization [28].

### *D. Comparison with Other Relaxations*

Table IV compares the spectral reference with other relaxations on the first 2,000 test channels of each level, all rounded by Proposition 3 and refined by EG-MaPRIS. The generalized power method [24], [25], $\boldsymbol{x} \leftarrow \mathrm{Proj}_K(\boldsymbol{A}\boldsymbol{x})$, is not monotone for an indefinite $\boldsymbol{A}$. Iterated from $\boldsymbol{u}^\kappa$, it raises the SER without search from $3.1 \times 10^{-3}$ to $1.6 \times 10^{-2}$. With the diagonal shift $\boldsymbol{A} + \gamma \boldsymbol{I}$, it is monotone but hardly moves. SDR with 50 Gaussian randomizations [14], [22] gives a better start at medium CCI and $1.0 \times 10^{-7}$ after one sweep, at about 74 times the time. Continuous ascent of $J_{EG}$ gives the best start and the best high-CCI result after refinement, but is by far the slowest. The relaxations do not form a monotone cost–quality hierarchy, because the proxy, $J_{EG}$ and the SER rank candidates differently. The spectral reference captures most of the gain at the cost of about one sweep.

TABLE IV
Relaxations rounded by Prop. 3: conditional SER without search (0), after one EG-MaPRIS sweep (1) and after convergence (c); 2,000 test channels per level; relative time per channel (spectral reference = 1)

| Start | time | med. 0 | med. 1 | med. c | high 0 | high 1 | high c |
|---|---|---|---|---|---|---|---|
| Unity phases | 0 | 0.17 | 0.0018 | $1.9 \times 10^{-4}$ | 0.38 | 0.038 | 0.007 |
| Random | 0 | 0.18 | 0.0025 | $4.1 \times 10^{-4}$ | 0.38 | 0.037 | 0.0062 |
| $\boldsymbol{u}^1$ | 0.15 | 0.023 | $2.7 \times 10^{-4}$ | $2.4 \times 10^{-5}$ | 0.065 | 0.0043 | 0.0017 |
| $\boldsymbol{u}^\kappa$ (spectral) | 1 | 0.0031 | $4.7 \times 10^{-5}$ | $4.5 \times 10^{-6}$ | 0.024 | 0.0016 | $7.1 \times 10^{-4}$ |
| GPM from $\boldsymbol{u}^\kappa$ | 1.3 | 0.016 | $1.7 \times 10^{-4}$ | $1.7 \times 10^{-5}$ | 0.055 | 0.0034 | 0.0011 |
| Shifted GPM from $\boldsymbol{u}^\kappa$ | – | 0.0032 | $7.9 \times 10^{-5}$ | $4.6 \times 10^{-6}$ | 0.024 | 0.0016 | $7.1 \times 10^{-4}$ |
| GPM from random | – | 0.24 | 0.0027 | $2.1 \times 10^{-4}$ | 0.42 | 0.03 | 0.0033 |
| SDR, 50 samples | 74 | $6.7 \times 10^{-4}$ | $1.0 \times 10^{-7}$ | $1.7 \times 10^{-7}$ | 0.0068 | $5.2 \times 10^{-4}$ | $2.6 \times 10^{-4}$ |
| Continuous $J_{EG}$ ascent | 480 | $1.2 \times 10^{-4}$ | $8.6 \times 10^{-5}$ | $1.0 \times 10^{-4}$ | $8.0 \times 10^{-4}$ | $3.9 \times 10^{-5}$ | $3.9 \times 10^{-5}$ |

### *E. Error Rate Versus SNR*

Fig. 5 evaluates (5) for the 80,000 gains $\kappa_i$ of each method at every SNR, with the phases fixed; it is free of Monte Carlo floors. Every MaPRIS curve approaches its noise-free SER at high SNR, from 0.022 (unity start) to 0.0021 (20 starts). These errors come from the phase selection and do not disappear as the SNR grows. After one EG-MaPRIS sweep from $\boldsymbol{u}^\kappa$, two receivers remain outside their sector; the converged curve has no floor on these test channels. By Proposition 2, this is a property of the sample, not of every channel. At low SNR, all methods are noise-limited and close. For converged EG-MaPRIS, (5) gives a BER of $4.3 \times 10^{-6}$, against $4.0 \times 10^{-6}$ observed. On 10,000 fresh channels, the same method gives SER $2.9 \times 10^{-5}$ with one noise-free error among 80,000 receivers.

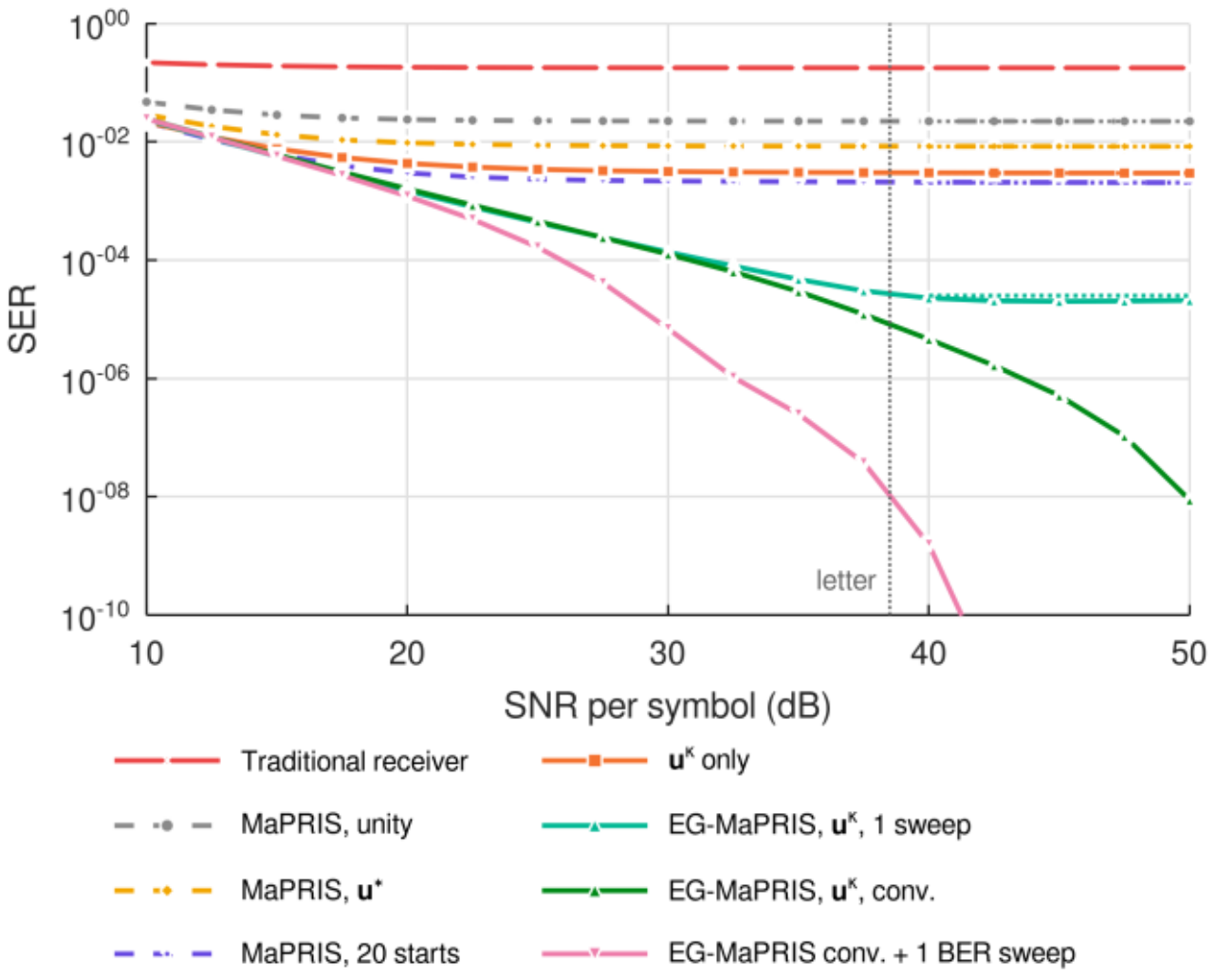

Fig. 5. Exact conditional SER (5) versus the SNR $1/P_{noise}$ at medium CCI for fixed phase configurations computed from $\mathbf{H}$ (Monte Carlo for the traditional receiver). Dashed: MaPRIS; solid: spectral reference and EG-MaPRIS; dotted: noise-free SER; the vertical line marks the nominal SNR of the other results.

### *F. Conditional-BER Refinement*

The final BER-MaPRIS sweep yields zero observed symbol errors over 1.36 million symbol decisions at medium interference, on the test and on the fresh channels (conditional BER $6.5 \times 10^{-9}$ and $4.5 \times 10^{-15}$). At high CCI, the same single sweep lowers the BER from $3.8 \times 10^{-4}$ to $4.5 \times 10^{-5}$, with seven instead of 57 receivers outside their sector. From $\boldsymbol{u}^\kappa$ directly, the same cost reaches only $5.6 \times 10^{-4}$ at high CCI: EG-MaPRIS provides the alignment, and the conditional BER the final margin. An assumed $P_{noise}$ between 2 dB below and 10 dB above the true one leaves the medium-CCI result unchanged; 10 dB below gives $1.0 \times 10^{-6}$.

*Channel-level reliability.* Conditional averaging integrates the noise exactly but not the channel distribution. Table V reports, over $L = 10^4$ channels, the mean conditional BER, its standard error and the share of the largest channel. It also gives the number of channels with a nonpositive margin and the one-sided 95% Clopper–Pearson bound on their probability. After the BER sweep, a single channel carries 99.9999% of the medium-CCI test mean. The six orders of magnitude between the test and fresh means reflect which rare channels are drawn. Zero observed errors do not establish a zero BER: with no channel having a nonpositive margin, the probability of such a channel is below $1 - 0.05^{1/L} = 3.0 \times 10^{-4}$. Medium-CCI values below about $10^{-8}$ in this paper are conditional means over the sampled channels; population claims would require rare-event methods.

TABLE V
Channel-level reliability of the conditional BER (10,000 channels per set). Columns: mean, standard error over channels and share of the largest channel. NF ch.: channels with a nonpositive margin, with the one-sided 95% upper bound on their probability. EG: $\boldsymbol{u}^{\kappa}$ + EG-MaPRIS; +BER: with one BER-MaPRIS sweep

| Set | Method | Mean BER | Std. error | Largest | NF ch. (bound) |
|---|---|---|---|---|---|
| Medium, test | EG | $4.3×10^{-6}$ | $2.0×10^{-6}$ | 42% | 0 ($3.0×10^{-4}$) |
| Medium, test | +BER | $6.5×10^{-9}$ | $6.5×10^{-9}$ | 99.9999% | 0 ($3.0×10^{-4}$) |
| Medium, fresh | EG | $1.5×10^{-5}$ | $6.5×10^{-6}$ | 28% | 1 ($4.7×10^{-4}$) |
| Medium, fresh | +BER | $4.5×10^{-15}$ | $1.5×10^{-15}$ | 22% | 0 ($3.0×10^{-4}$) |
| High, test | EG | $3.8×10^{-4}$ | $4.7×10^{-5}$ | 3.1% | 56 ($7.0×10^{-3}$) |
| High, test | +BER | $4.5×10^{-5}$ | $1.6×10^{-5}$ | 14% | 7 ($1.3×10^{-3}$) |
| High, fresh | EG | $4.3×10^{-4}$ | $5.2×10^{-5}$ | 2.9% | 66 ($8.1×10^{-3}$) |
| High, fresh | +BER | $8.2×10^{-5}$ | $2.3×10^{-5}$ | 7.6% | 13 ($2.1×10^{-3}$) |

## *G. Robustness*

*Channel-estimation errors.* The phases and the own-link compensation are computed from $\widehat{\mathbf{H}} = \mathbf{H} + \boldsymbol{E}$ with $\boldsymbol{E}_{in} \sim \mathcal{CN}(0, \sigma_e^2\, \mathbb{E}|\boldsymbol{h}_{in}|^2)$ [43]; the detector sees $\mathbf{H}$. At $\sigma_e^2 = 10^{-3}$, EG-MaPRIS still has 36 and 16 times fewer errors than MaPRIS at medium and high CCI (Fig. 6), and at $\sigma_e^2 = 10^{-2}$ 4.3 and 4.1 times. The BER sweep exploits small margins and loses its advantage beyond $\sigma_e^2 \approx 10^{-2}$. Corollary 1 explains this: the design gain differs from the actual one by $|e_i| \leq \epsilon_i = \sum_n |\boldsymbol{h}_{in} - \widehat{\boldsymbol{h}}_{in}|$. Checked a posteriori with the realized errors, the design margin exceeds $\sqrt{2}\epsilon_i$ for 99.8% of the receivers with EG-MaPRIS against 98.7% with MaPRIS at $\sigma_e^2 = 10^{-3}$ and medium CCI. No certified receiver left its sector.

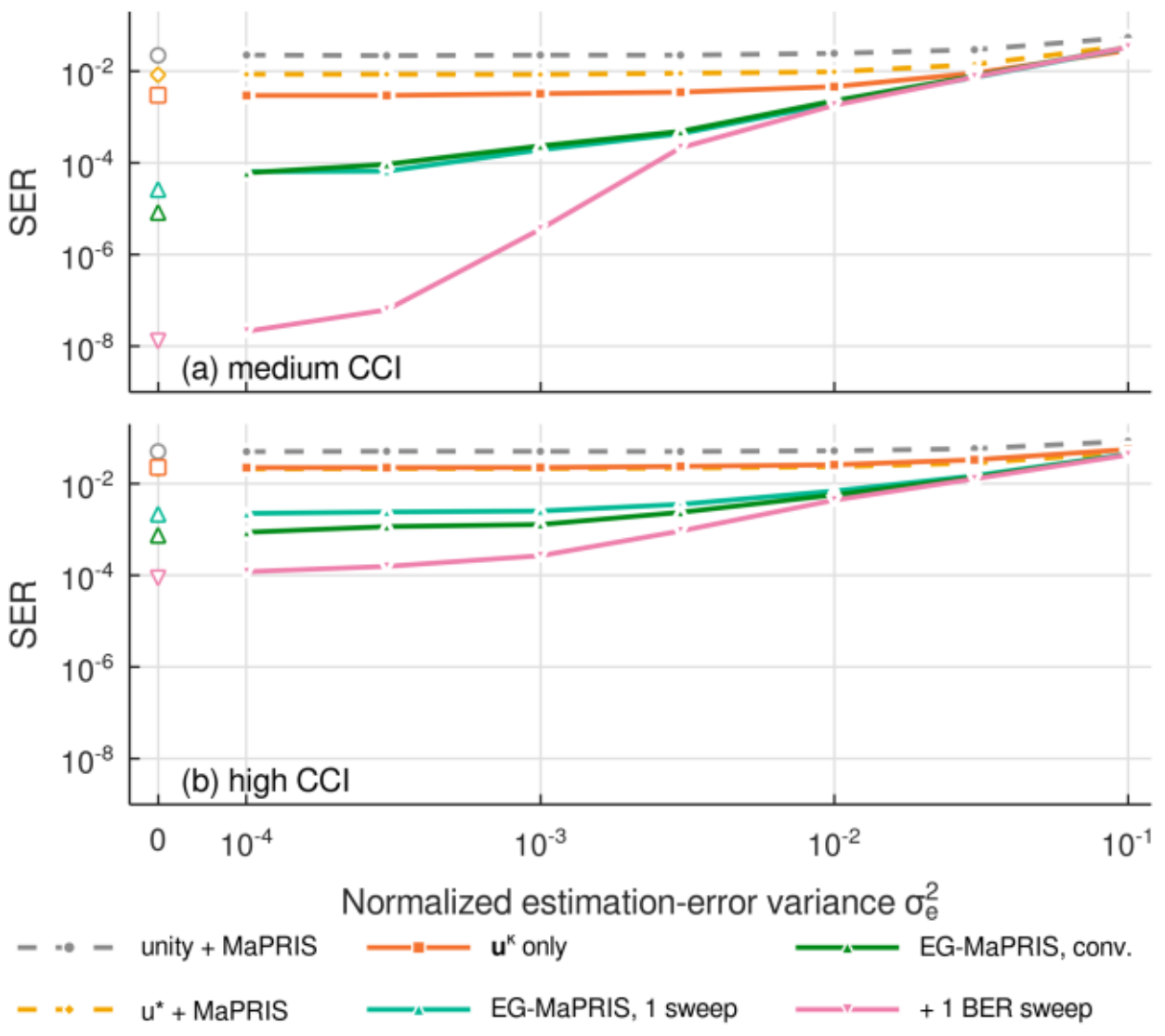

Fig. 6. Exact conditional SER versus the normalized channel-estimation error variance $\sigma_e^2$; phases and own-link compensation computed from $\widehat{\mathbf{H}}$, detection on $\mathbf{H}$; 10,000 test channels per level.

*Blocked own links.* With each own link blocked with probability 0.25, the SER is $3.3 \times 10^{-2}$ for MaPRIS, $1.7 \times 10^{-3}$ for EG-MaPRIS and $5.8 \times 10^{-4}$ after the BER sweep. With all own links blocked, EG-MaPRIS from unity phases equals MaPRIS, as Proposition 1(iv) states.

*Network size and phase set.* Table VI varies $N$ at fixed per-link interference power, so that the SIR falls with $N$, and $K$ for $N = 8$. Converged EG-MaPRIS has 90 to 180 times fewer errors than MaPRIS at medium CCI for every $N$, and 10 to 50 times fewer at high CCI. With $K = 4$, the coarse grid leaves less freedom to serve all receivers at once. At a fixed aggregate SIR of 5.5 dB, with the cross-link variance scaled by $7/(N-1)$, the BER sweep reaches conditional SERs near $10^{-14}$ for $N = 8$, 12 and 16. These very small values are subject to the caveats above.

TABLE VI
Conditional SER versus the number of pairs $N$ and phases $K$ (2,000 channels per case)

| $N, K$, CCI | SIR (dB) | $\boldsymbol{u}^{\star}$ + MaPRIS | $\boldsymbol{u}^{\kappa}$ | $\boldsymbol{u}^{\kappa}$ + EG | + BER sweep | 10 starts EG |
|---|---|---|---|---|---|---|
| 4, 8, med. | 9.2 | 0.0076 | $5.5×10^{-4}$ | $4.3×10^{-5}$ | $2.3×10^{-14}$ | $1.9×10^{-5}$ |
| 4, 8, high | 3.2 | 0.025 | 0.0067 | $5.3×10^{-4}$ | $1.2×10^{-4}$ | $5.3×10^{-5}$ |
| 8, 8, med. | 5.5 | 0.0084 | 0.004 | $5.6×10^{-5}$ | $2.3×10^{-14}$ | $1.4×10^{-7}$ |
| 8, 8, high | −0.5 | 0.022 | 0.025 | 0.0012 | $3.5×10^{-4}$ | $6.5×10^{-6}$ |
| 12, 8, med. | 3.6 | 0.0089 | 0.0071 | $5.2×10^{-5}$ | $9.9×10^{-15}$ | $1.4×10^{-5}$ |
| 12, 8, high | −2.4 | 0.024 | 0.041 | 0.0017 | $1.7×10^{-4}$ | $6.6×10^{-6}$ |
| 16, 8, med. | 2.2 | 0.01 | 0.013 | $1.1×10^{-4}$ | $3.1×10^{-5}$ | $1.5×10^{-7}$ |
| 16, 8, high | −3.8 | 0.024 | 0.053 | 0.0025 | $4.9×10^{-4}$ | $3.9×10^{-5}$ |
| 8, 4, med. | 5.5 | 0.019 | 0.0031 | $2.6×10^{-4}$ | $6.3×10^{-5}$ | $2.1×10^{-5}$ |
| 8, 4, high | −0.5 | 0.049 | 0.029 | 0.0073 | 0.0025 | $9.4×10^{-4}$ |
| 8, 16, med. | 5.5 | 0.0054 | 0.0052 | $3.0×10^{-5}$ | $1.6×10^{-14}$ | $3.0×10^{-6}$ |
| 8, 16, high | −0.5 | 0.013 | 0.03 | $4.6×10^{-4}$ | $2.1×10^{-14}$ | $2.6×10^{-5}$ |

## *H. Learning*

Within the MaPRIS objective, learning helps moderately: the best residual MLP reaches 0.0101, and MaPRIS converges from it to 0.0066. Under EG-MaPRIS, the residual networks trained on $\boldsymbol{u}^{\kappa}$ reproduce the reference in 75–99.9% of the channels and are slightly worse than $\boldsymbol{u}^{\kappa}$ itself. This concerns the evaluated labels, architectures and losses, not learned predictors in general.

## *I. Decision Time and Channel Aging*

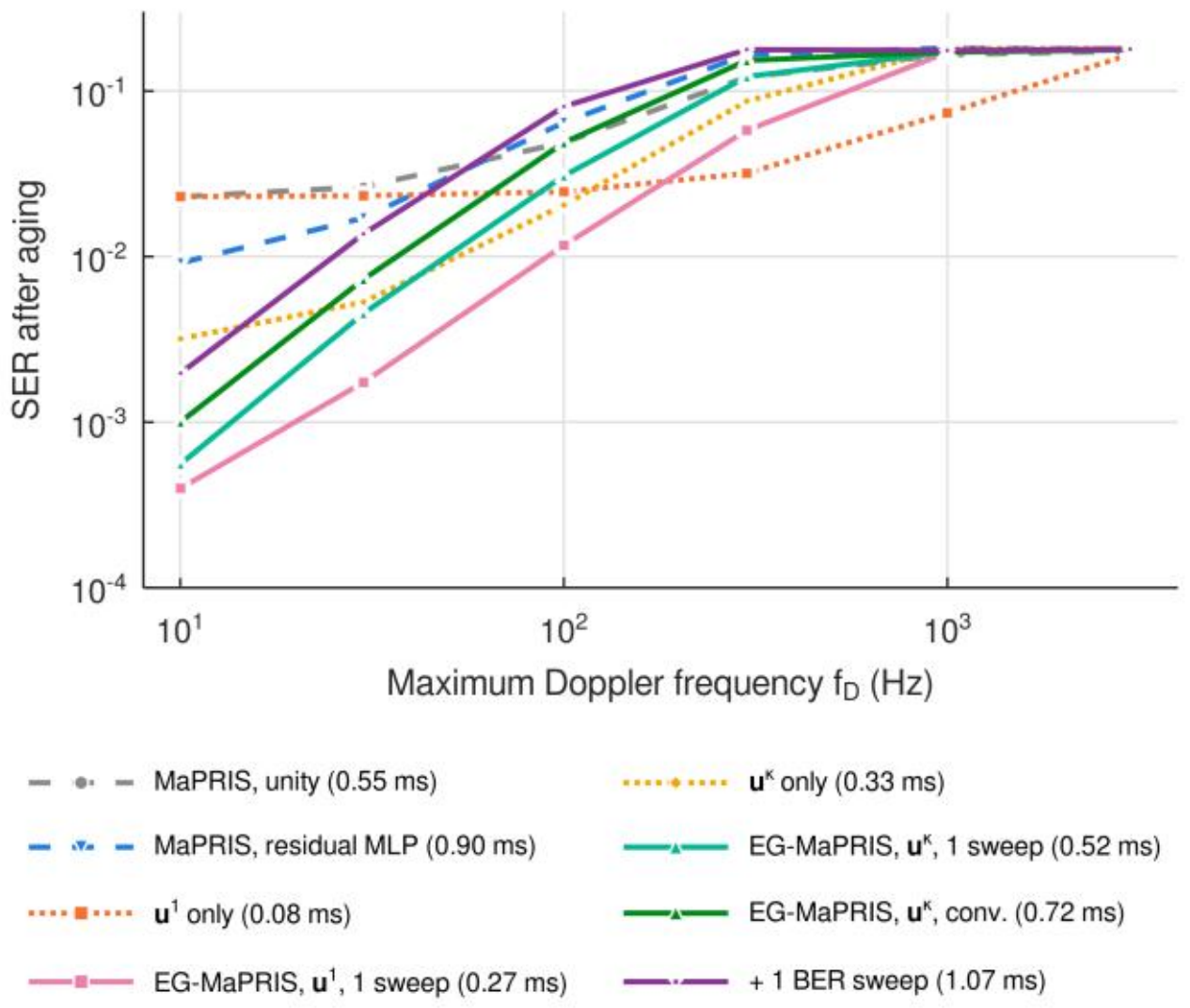

Fig. 7. Monte Carlo SER when the phases are applied to a channel aged by the median decision time $\tau$ (in parentheses; all eight pipelines timed in one

interleaved benchmark), $\mathbf{H}_a = \rho\mathbf{H} + \sqrt{1-\rho^2}\boldsymbol{E}_a$, $\rho = J_0(2\pi f_D \tau)$; medium CCI.

Fig. 7 applies each decision to a channel aged by its median CPU time $\tau$ with Jakes correlation [44], [45]. All eight pipelines were timed in one interleaved benchmark on one core of a 2.1-GHz processor. For small $f_D\tau$, aging acts like an estimation error of variance $1 - \rho^2 \approx 2\pi^2 f_D^2 \tau^2$, about $2 \times 10^{-3}$ for the BER-refined pipeline at 10 Hz. The static ranking therefore changes already at the lowest tested nonzero Doppler frequency, 10 Hz. The BER-refined pipeline (1.07 ms) is overtaken there by one EG-MaPRIS sweep from $\boldsymbol{u}^1$ (0.27 ms), which stays best up to 100 Hz. From 300 Hz on, $\boldsymbol{u}^1$ alone (0.08 ms) is best. No learned predictor is best at any Doppler frequency. With $k$ times faster pipelines, every curve moves to $k$ times higher Doppler frequencies; the times exclude CSI acquisition and control delivery.

## VIII. DISCUSSION

### *A. Are Zero Observed Errors Expected?*

The final BER-MaPRIS sweep yields zero observed symbol errors over 1.36 million symbol decisions at medium interference, without supplying the data symbols to the phase-selection algorithms. Because such a result calls for an explanation, we trace it in five steps, with one real test channel (Fig. 8).

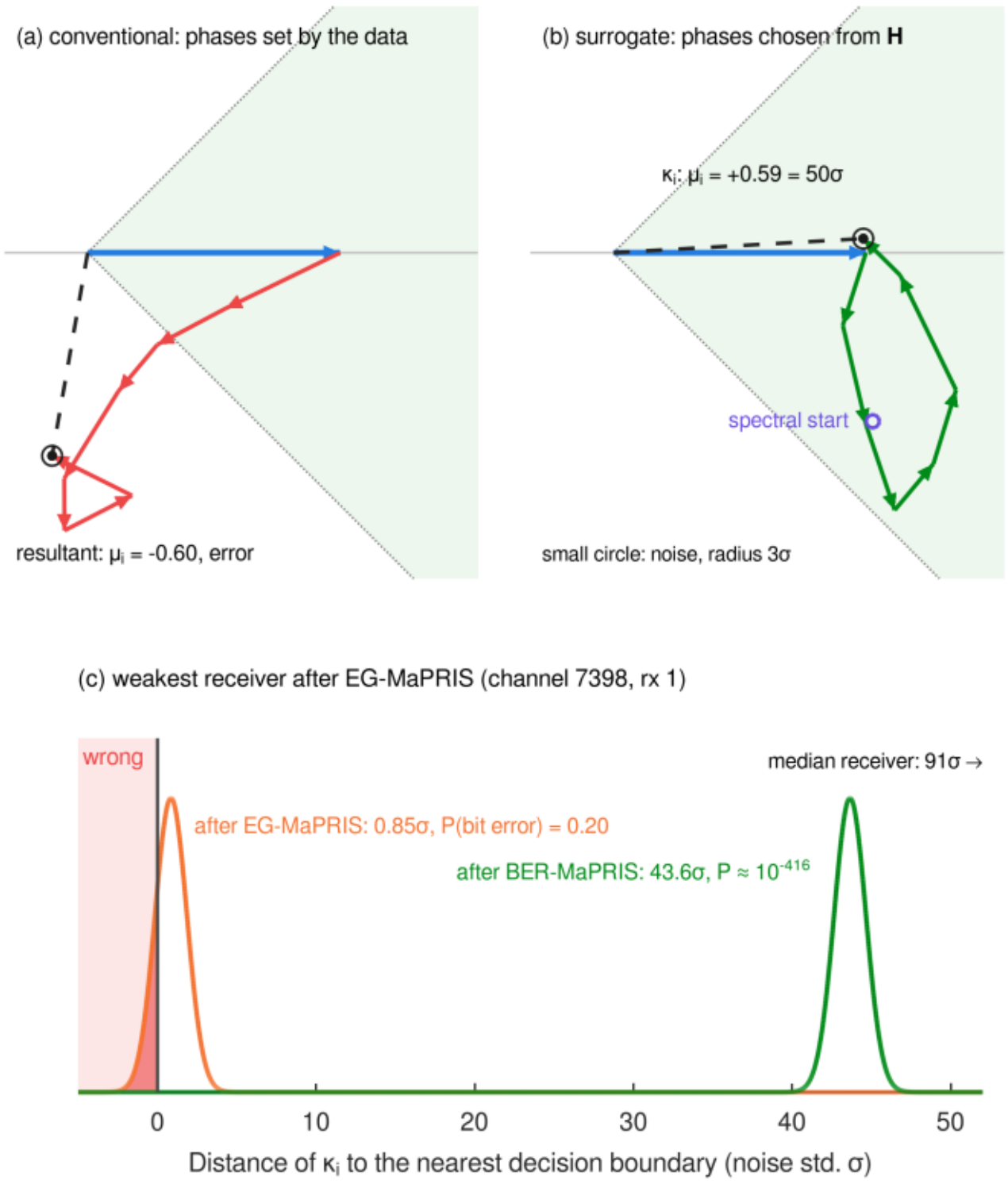

Fig. 8. Why zero errors are possible. (a), (b) Phasor addition in the frame of the desired symbol at rx 7 of test channel 431, where the traditional receiver errs for the first data symbol. Shown are the own link (blue) and the seven interference contributions, head to tail and ordered by angle. Panel (a) uses the data-driven phases of conventional transmission. Panel (b) uses the surrogate phases after EG-MaPRIS and one BER-MaPRIS sweep. Dashed: effective gain; shaded: correct decision sector; small circle: radius $3\sigma$, $\sigma = \sqrt{P_{noise}/2}$. (c) Gaussian noise around the gain of the weakest receiver after EG-MaPRIS (channel 7398, rx 1), before and after the BER-MaPRIS sweep. The shaded tail is its bit error probability.

*1) Interference arrows that point the right way.* At a receiver, the detector sees a sum of arrows (phasors) in the frame of the desired symbol. These are the own link $\alpha_{ii}$ (blue) and one arrow per interfering transmitter. In conventional co-channel transmission, every interferer sends its own data, so the direction of its arrow is set by an independent data symbol (Fig. 8(a)). The seven red arrows point in many directions, and their sum leaves the correct sector ($\mu_i = -0.60$). In surrogate-symbol transmission, the transmit phases are not set by the data but chosen from $\mathbf{H}$. The same seven arrows, with the same lengths, can be turned so that they support the desired symbol (Fig. 8(b)). Here the interference amplitudes add up to 1.48, more than twice the own-link amplitude of 0.64, yet $\kappa_i$ ends deep inside the sector ($\mu_i = +0.59$).

*2) Three stages, one goal.* The spectral reference puts $\kappa_i$ close to the target in one shot (open circle in Fig. 8(b), $\mu_i = 0.23$). EG-MaPRIS then aligns the complete gains of all receivers ($\mu_i = 0.59$). Finally, BER-MaPRIS works on the few receivers whose margins are still small. Fig. 8(c) shows the weakest of all 80,000 receivers after EG-MaPRIS. Its gain lies only 0.85 noise standard deviations from a decision boundary, so that the bit decided by that boundary is wrong with probability 0.20. One BER-MaPRIS sweep moves it to 43.6 standard deviations, where its bit error probability is about $10^{-416}$.

*3) The big problem is interference, not noise.* At the operating point, the SIR is 5.5 dB and the SNR 38.5 dB ($P_{noise} = 1.41 \times 10^{-4}$): the interference is 33 dB stronger than the noise. The small circle in Fig. 8(b) has radius $3\sigma$, $\sigma = 0.0084$. The distance of $\kappa_i$ to the nearest decision boundary is $\mu_i/\sqrt{2}$, i.e., $\mu_i/\sqrt{P_{noise}}$ noise standard deviations, and this ratio is the argument of the dominant Gaussian tail in (5). Once the interference has been turned into support, this distance is measured in tens of $\sigma$. After the BER sweep, the median receiver is $91\sigma$ away, and 99% of the 80,000 receivers are more than $17.6\sigma$ away, where $Q(17.6) \approx 10^{-69}$. Only one receiver is closer than $5.6\sigma$ ($Q \approx 10^{-8}$), at $3.1\sigma$, in the single channel that carries 99.9999% of the conditional BER (Table V). The algorithms solve the big problem; the small one was small from the start.

*4) The receiver phase is a key, not a copy of the data.* The phase-selection algorithms use only $\mathbf{H}$, the phase set and, for BER-MaPRIS, $P_{noise}$. They never see the data symbols. The receiver-phase index acts as a rotation key rather than as a direct copy of the data bits. It travels over a separate control channel that [4] assumes free of CCI within the coherence time (its Assumptions A4 and A5). Here this channel is also assumed error free. The receiver combines the key with the received co-channel RF signal before detection, and only this combination gives (1). A locked box and its key illustrate the two roles. The RF signal is the box: given $\mathbf{H}$ and the transmit phases, it does not depend on the data. The index is the key:

for a single symbol, it does not identify the data to a receiver that does not know its transmit phase. Only box and key together reveal the symbol. Quantum teleportation [46] has a similar structure. Alice sends Bob two classical bits, and Bob applies the corresponding Pauli correction to his half of an entangled pair. Neither the two bits nor Bob's qubit alone carries the transmitted state. These analogies only describe the signal flow; they prove neither secrecy nor statistical independence. The index is a deterministic function of the data and the transmit phase. Within a coherence block, the differences between the indices of one receiver reveal the differences between its data symbols. The zero-error result therefore holds under ideal control delivery and is not a claim of a capacity gain. The cost of the control channel is discussed in Section VIII-C.

*5) Zero observed errors are consistent with the predicted error probability.* The conditional BER of the refined phases, $6.47 \times 10^{-9}$, predicts $2.72 \times 10^{6} \times 6.47 \times 10^{-9} = 0.018$ bit errors in the experiment. By Markov's inequality, the probability of at least one error is at most 0.018, so that zero errors are observed with probability at least 98.2%, without any independence assumption. The same prediction is accurate where errors do occur: 31,735 expected against 31,714 observed bit errors for MaPRIS, and 11.6 against 11 for converged EG-MaPRIS. Zero observed errors are thus what the theory predicts. They are not a zero-error guarantee. The BER is conditional on the sampled channels and dominated by rare channels (Table V), and Proposition 2 rules out a universal zero floor. Lower SNR, imperfect CSI (Fig. 6) or channel aging (Fig. 7) raise the error rate.

In short, phase freedom, an objective that measures what the detector sees, a final refinement on the exact error probability, and a high SNR with ideal receiver-phase signaling explain the result. No data enter the phase selection.

### *B. Assumptions and Open Issues*

The results assume, as [4] does, perfect channel knowledge at a central unit, a reliable receiver-phase control channel and a block-constant channel. With $K = 8$ transmit phases and QPSK, the receiver-phase index takes eight values, i.e., 3 uncoded bits per symbol for 2 bits of data. This cost must enter any end-to-end comparison; the paper improves the phase selection within the architecture of [4] and claims no capacity gain. If the control channel delivers a wrong phase with probability $p_c$, the end-to-end SER is at most $P_{s,i} + p_c$; a correspondingly small $p_c$ is sufficient. CSI acquisition, phase selection and control delivery must together fit into the coherence time, of which Fig. 7 accounts only for the selection. Open questions are a design that maximizes certified margins (Corollary 1), receiver-phase indices shorter than the data symbol, distributed and hardware implementations, rare-event estimation and learning of joint phase corrections.

## IX. CONCLUSION

The error rate of surrogate-symbol phase selection is limited by the MaPRIS objective rather than by its search. Aligning the complete effective gain, at the same per-sweep complexity, reduces the SER by one to two orders of magnitude. A spectral initialization with exact rotation-optimized rounding, followed by EG-MaPRIS to convergence, leaves no noise-free error on the 10,000 medium-CCI test channels. The spectral reference has the form of an angular synchronization of the phase offsets requested by the cross links, and its proxy bounds the effective-gain objective from below on a region. The final BER-MaPRIS sweep yields zero observed symbol errors over 1.36 million symbol decisions at medium interference, without data at the phase selection and without training. This agrees with the exact error probability, which predicts 0.018 errors under ideal receiver-phase signaling at 38.5 dB SNR. Such small error rates are conditional means dominated by rare channels, and Proposition 2 rules out a universal zero floor. The gains persist from 4 to 16 pairs and degrade gracefully with channel-estimation errors; under fast fading, the decision time selects the best pipeline.

*Acknowledgment:* The author used AI assistants (ChatGPT, OpenAI; Claude, Anthropic) for code, simulations and drafting, and reviewed and verified all content.